\documentclass[twocolumn, aip,
apl,
reprint, superscriptaddress, nofootinbib]{revtex4-1}

\usepackage[T2A]{fontenc}
\usepackage[utf8]{inputenc}
\usepackage{ulem}

\usepackage{amssymb}
\usepackage{amsmath}
\usepackage{graphicx}

\begin{document}

\title{Implementation of a flux-based superconducting sigma neuron for perceptron-type neural networks}

\author{Evgeny~Zhardetsky}
\affiliation{ISSP RAS, 2 Akademika Osipyana Street, Chernogolovka, 142432, Russia}
\affiliation{HSE University, 20 Myasnitskaya str., Moscow, 101000, Russia}
\author{Liubov~Karelina}
\affiliation{ISSP RAS, 2 Akademika Osipyana Street, Chernogolovka, 142432, Russia}
\author{Nikita~Shuravin}
\email{shuravin@issp.ac.ru}
\affiliation{ISSP RAS, 2 Akademika Osipyana Street, Chernogolovka, 142432, Russia}
\author{Fedor~Razorenov}
\affiliation{ISSP RAS, 2 Akademika Osipyana Street, Chernogolovka, 142432, Russia}
\affiliation{MIPT, 9 Institutsky per., Dolgoprudny, 141700, Russia}
\author{Nikolay~Sokolov}
\affiliation{ISSP RAS, 2 Akademika Osipyana Street, Chernogolovka, 142432, Russia}
\affiliation{MIPT, 9 Institutsky per., Dolgoprudny, 141700, Russia}

\author{Vitaly~Bol'ginov}
\email{bolg@issp.ac.ru}
\affiliation{ISSP RAS, 2 Akademika Osipyana Street, Chernogolovka, 142432, Russia}

\date{\today}

\begin{abstract}
We report the successful implementation of a superconducting sigma neuron in which the input and output signals are represented by magnetic flux.
The experimental sample was a single-junction Josephson interferometer fabricated as a multilayer thin-film structure above a superconducting screen.
The dimensions and shapes of the superconducting electrodes were designed to satisfy theoretical constraints, taking into account our previous work in this area.
As expected, the transfer function of the sample was quasiperiodic and could be approximated by a logistic function with a deviation of roughly 0.3\% within a single quasiperiod.
The main design challenge was related to the interaction between the input and readout elements which bypasses the nonlinear flux transformation provided by the neuron.
Several methods for suppressing this interaction were validated experimentally and numerically.
These approaches can be used to reduce neuron dimensions and/or to arrange an array of flux-based neurons on a common superconducting screen when designing superconducting neural networks.

\end{abstract}


\maketitle 

A development of energy-efficient hardware for artificial neural networks based on superconducting technologies has attracted research interest for several recent decades
\cite{
Mizugaki1993,
Yamanashi2013,
Schegolev3,
Segall2017,
toomey2020superconducting,
GoldenBioSFQ2025,
Wang2026}.
Nowadays, the increasing scale and complexity of artificial intelligence tasks have fueled interest in alternative hardware implementations of neural networks \cite{Ueno2025,GoldenBioSFQ2025}, due to the challenges associated with cooling and power consumption in high-performance computing devices.
As early as 1993, Mizugaki et al. demonstrated\cite{Mizugaki1993} a two-bit analog-to-digital converter based on a superconducting Hopfield-type neural network\cite{hopfield1982neural}, modifications of which have found applications in modern artificial intelligence models\cite{ramsauer2020hopfield, hopfield2025nobel}.
Stochastic SFQ logic is actively developing \cite{kondo2005design, Onomi2008, Yamanashi2013} in which data are represented by the frequency of single-flux-quantum (SFQ) pulses.
The main objective in this approach is to develop a family of circuit elements that can subsequently be assembled into an artificial neural network.
An alternative approach involves biomorphic Josephson devices that reproduce the spiking activity and synchronization of nerve cells.
Such devices can be based on conventional rapid single-flux-quantum circuitry \cite{Segall2017, SemenovBioSFQ2023} or employ unconventional Josephson devices with the required properties \cite{skryabina2022superconducting, gubochkin2025design, GoldenBioSFQ2025}.

In a multilayer neural network, artificial neurons perform nonlinear signal transformations according to a prescribed mathematical law \cite{review:dubey2022activation}.
Therefore, the main characteristic of a neuron is its transfer function (TF), which relates the output signal to the input one.
Early theories of neural network training using backpropagation method assumed sigmoid-type TFs \cite{rumelhart1986learning}, although other types of TF are also widely used today\cite{review:dubey2022activation, review:lederer2021activation, review:kunc2024three}.
Within stochastic SFQ logic, the first experimental implementation of a sigmoid-type TF, namely a logistic function, was reported by Yamanashi et al.\cite{Yamanashi2013}.
A ReLU transfer function was implemented in Ref.~\onlinecite{Ueno2025}.
More recently, a 3$\times$3 array of superconducting artificial neurons capable of performing various analog functions was reported \cite{GoldenBioSFQ2025}.

An alternative approach to creating artificial superconducting neurons was proposed in Refs.
\onlinecite{Schegolev3,
klenov2018energy,
Soloviev2018,
klenov2019neuron,
schegolev2021superconducting,
Schegolev20,
bastrakova2021dynamic,
schegolev2022tunable,
Bastrakova2022}
.
The authors showed that a single-junction Josephson interferometer (a superconducting quantron \cite{Likharev1982}) shunted by an additional inductance can perform a sigmoidal transformation of magnetic flux, provided that certain relations between the inductances of its elements are satisfied.
The shunt inductance forms the output arm of the neuron and generates the output magnetic flux.
The advantages of this approach are a simple circuit architecture \cite{Schegolev3} and a low energy dissipation, which can potentially be reduced to the fundamental limit of $kT\ln2$ per operation\cite{Soloviev2018}.
In principle, such devices can operate in the quantum regime, making them compatible with quantum processors and allowing a neuron to serve as an additional qubit while retaining its classical functionality\cite{Bastrakova2022, pashin2023bifunctional}.
An experimental implementation of a flux-based sigma neuron was the main objective of the present work.

\begin{figure}
    \centering
        \includegraphics[width=0.96\linewidth]{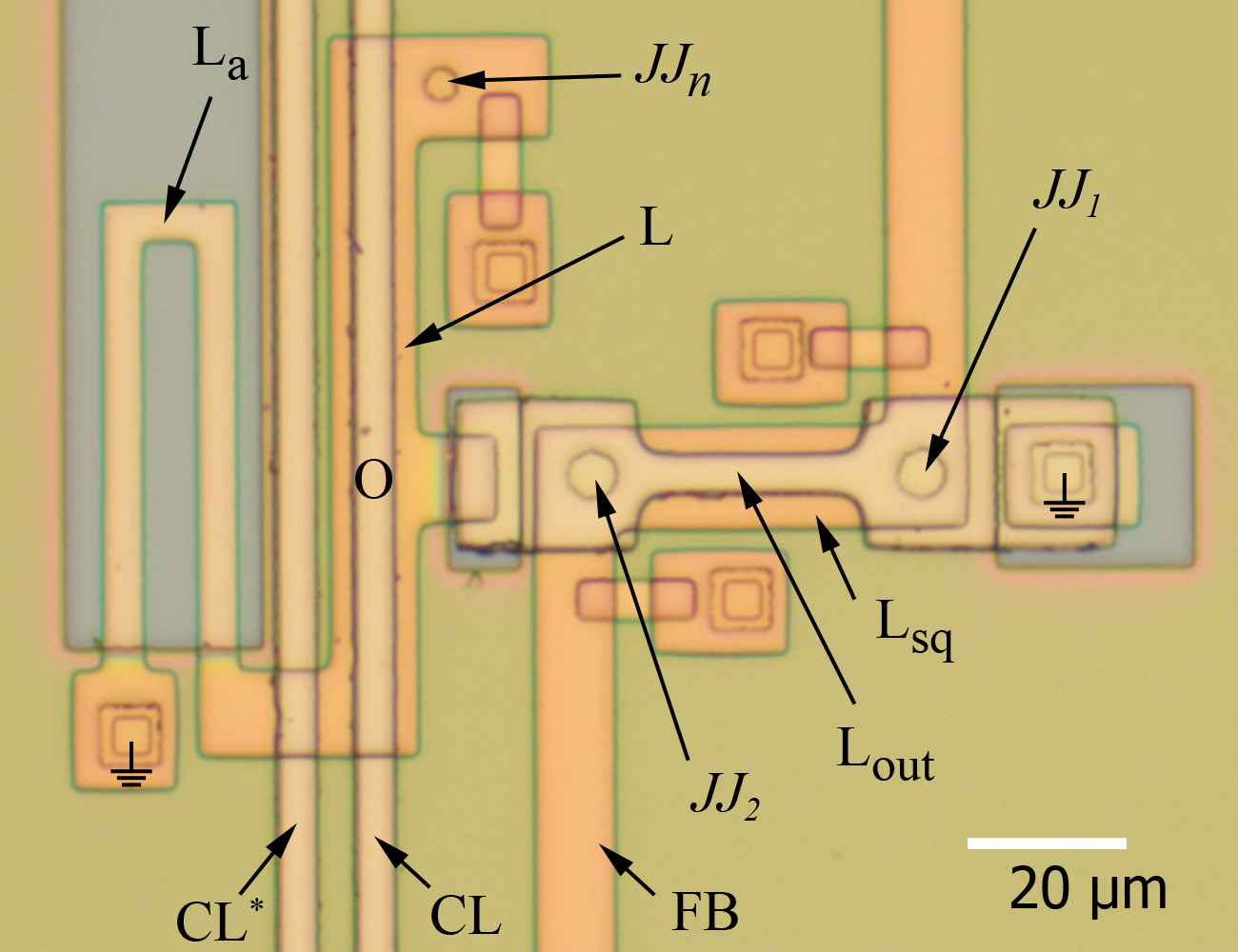}
        \caption{Microphotograph of the fabricated sigma neuron (sample~1).
        The figure shows the control line \(CL\) and the additional reverse branch \(CL^{*}\); the three neuron arms (\(L\), \(L_a\), and \(L_{\mathrm{out}}\)) with common point \(O\), and the neuron's Josephson junction \(JJ_n\);  the two-junction read-out SQUID with Josephson junctions \(JJ_{1,2}\), loop \(L_{\mathrm{sq}}\) and the feedback line \(FB\) connected to it.
        Grounding symbols mark the galvanic connection of the neuron to the superconducting screen.}
    \label{fig:1_photo}
\end{figure}

The experimental sample (see the photograph in Fig.~\ref{fig:1_photo}) was a thin-film multilayer structure fabricated above a superconducting screen.
The sample contained three superconducting niobium layers separated by SiO$_2$ insulating ones.
The first layer (M1, 200~nm thick) served as a superconducting screen and a common base electrode for all Josephson junctions.
The second and third layers (M2 and M3, 250 and 350~nm thick, respectively) were used to form the inductive elements. Also M2 serves as the counter electrodes of the Josephson junctions.
All Josephson junctions had Al--AlO$_x$ tunnel barriers with a critical current density of approximately 150~A/cm$^2$.
They were shunted by 0.8--1.2~$\Omega$ molybdenum resistors to suppress capacitive hysteresis in the current-voltage characteristics.
More details of the fabrication process and the principal process parameters are presented in Refs.~\onlinecite{tarasova2026capabilities, dmitiriev1999niobium}.

As was proposed theoretically \cite{Soloviev2018}, the sigma-neuron consisted of three arms  (see $L,~L_a$, and $L_{out}$ in Fig.~\ref{fig:1_photo}) connected to the common point ``O'' at one end and to a common electrode (i.e. the superconducting screen) at the
other end.
The overall layout retained a T-shape, resembling the circuit scematic in Ref.~\onlinecite{Soloviev2018}.
The input arms $L$ and $L_a$ were fabricated in the layer M2 and inductively coupled \textit{(with coupling constants $M_J$ and $M_a$, respectively)} to the control line (``CL'') fabricated in layer M3.
The output arm $L_{out}$ contained a section fabricated in layer M3 that provided the mutual inductance $M_{out}$ with $L_{sq}$, which was fabricated entirely in layer M2.
$L_{sq}$ is inductance of a two-junction SQUID (``sq'' element) with Josephson junctions JJ$_{1,2}$.

The input signal represents a magnetic flux generated by the control current $I_{CL}$ flowing through the control line ``CL''.
The output signal was measured by compensating for changes in the magnetic flux in ``sq'' while sweeping $I_{CL}$.
This was achieved using a feedback line (``fb'') connected to the SQUID loop ``sq''.
As shown in Ref.~\onlinecite{Sigma2023}, the feedback current $I_{fb}$ is linearly related to the magnetic flux generated by the neuron's output inductor ``out''.
Thus, the transfer function of our sigma neuron was represented by the dependence $I_{fb}(I_{CL})$.
For arbitrary values of the inductances listed above, the TF is described by the following single-parameter representation\cite{JETPL2024}:
\begin{equation}\label{eq:transfers}
\left\{
\begin{aligned}
    I_{cl} &= \frac{T_{cl}}{2\pi}\left(\varphi+\alpha\sin\varphi\right)+\delta_{cl},\\
    I_{fb} &= \frac{T_{fb}}{2\pi}\left(\varphi+\sigma\sin\varphi\right)+\delta_{fb}.
\end{aligned}
\right.
\end{equation}
The coefficients $T_{cl}$ and $T_{fb}$ determine the periods in the input and output currents, respectively, whereas $\alpha$ and $\sigma$ determine the shape of the TF.
All these quantities can be expressed in terms of the inductances of the neuron arms, measured in units of the Josephson inductance $L_J=\Phi_0/2\pi I_c$.
The addends $\delta_{cl}$ and $\delta_{fb}$ also depend on the initial state of the readout unit ``sq'' and determine the position of the central point of the TF in the $I_{fb}(I_{cl})$ plot\cite{JETPL2024}.

When the interferometer described above operates as a sigma neuron, the domain of its TF is restricted to a single period of Eq.~\eqref{eq:transfers}, corresponding to a change in the Josephson phase $\varphi$ from $0$ to $2\pi$\cite{Schegolev3}.
In normalized form, this gives a function $f(x)$ on the interval $[0,1]$, where ${f=(I_{fb}-\delta_{fb})/ T_{fb}}$ and ${x=(I_{cl}-\delta_{cl})/ T_{cl}}$.
A zero derivative at the boundaries of the domain, ${f'(0)=f'(1)=(\sigma+1)/(\alpha+1)=0}$, was proposed as a criterion for a sigmoid-type TF\cite{Soloviev2018}.
This criterion is satisfied when\cite{JETPL2024}
\begin{equation} \label{eq:sigma=-1}
    \sigma=-1.
\end{equation}
More specifically, the logistic function is commonly considered the target TF within the sigmoid family of functions\cite{Schegolev3}:
\begin{equation} \label{eq:logistic}
    g(x) = 1 / [1 + \exp(-(x - 0.5) / \gamma)],
\end{equation}
where $\gamma$ is a free parameter.
When condition~\eqref{eq:sigma=-1} is satisfied, the root-mean-square deviation of $f(x)$ from $g(x)$ over $[0,1]$ is minimized~\cite{JETPL2024} at
\begin{equation} \label{eq:alpha=0.377}
    \alpha=0.377.
\end{equation}

For sample designing, condition
\eqref{eq:sigma=-1} can be reformulated as an equation for the quantity $L_a$.
In the simplest case $\sigma=(L-L_a)/L_J$ and eq.~(\ref{eq:sigma=-1}) takes the form:
\begin{equation} \label{eq:L_a=L+L_J}
L_a=L+L_J.
\end{equation}
In other words, to achieve a correspondence between the TF and the logistic function \eqref{eq:logistic}, it is necessary to ensure the equality of the neuron’s receiving elements' inductances, taking into account the effective Josephson junction inductance $L_{J}$\cite{Soloviev2018, Sigma2023}.
The simplest case\cite{Soloviev2018} assumes no crosstalk between the neuron elements and equal sensitivities $M_{a,J}$ of elements ``a'' and ``J'' to the input signal ($M_{a}=M_{J}$).
However, the latter is not a necessary condition for implementing a sigma neuron.
In Ref.~\onlinecite{JETPL2024}, we have shown that asymmetric input coupling ($M_{a}\neq M_{J}$)
modifies Eq.~\eqref{eq:L_a=L+L_J} as follows:
\begin{equation} \label{eq:L_a=M_a/M_J*(L+L_J)}
L_a=\frac{M_{a}}{M_{J}}(L+L_J),
\end{equation}
providing additional design flexibility.
For example, choosing $M_{a}<M_{J}$ reduces the target value of $L_a$, facilitating miniaturization of this inductor.
This possibility was tested experimentally in the present work ($M_{a}/M_{J} \approx 0.6$).
However, an ultimate miniaturization of the sample was not an objective here, since the main attention was paid to achieving the target TF shape.

The main design tasks involved choosing the shapes and relative positions of the inductors, which represented a segmented striplines.
The segment lengths were calculated to satisfy the conditions~\eqref{eq:sigma=-1} and \eqref{eq:alpha=0.377}.
For this purpose, we have performed \cite{Karelina2026wxLL} a numerical simulations using wxLL software \cite{Khapaev1996}, which calculates the inductances per unit length for the cross sections in use.
The final design verification was performed using 3D-MLSI software\cite{Khapaev2001}, which calculates inductance matrices for the actual three-dimensional sample geometry.
Previous tests\cite{Karelina2026wxLL, tarasova2026capabilities} showed that the simulations were accurate to within 8\% for the fabrication process of the ``Cryointegral'' unique scientific facility.
The Josephson inductance was designed to be 16.5~pH, corresponding to a critical current of 20~$\mu$A of the neuron JJ.
The experimental value of $I_c$, inferred from the current--voltage characteristics of the readout SQUID, was only 5\% lower.
Thus, the expected accuracy in realizing the target values~\eqref{eq:alpha=0.377} and \eqref{eq:sigma=-1} is approximately 10\%.

\begin{figure}
\centering
\includegraphics[width=0.96\linewidth]{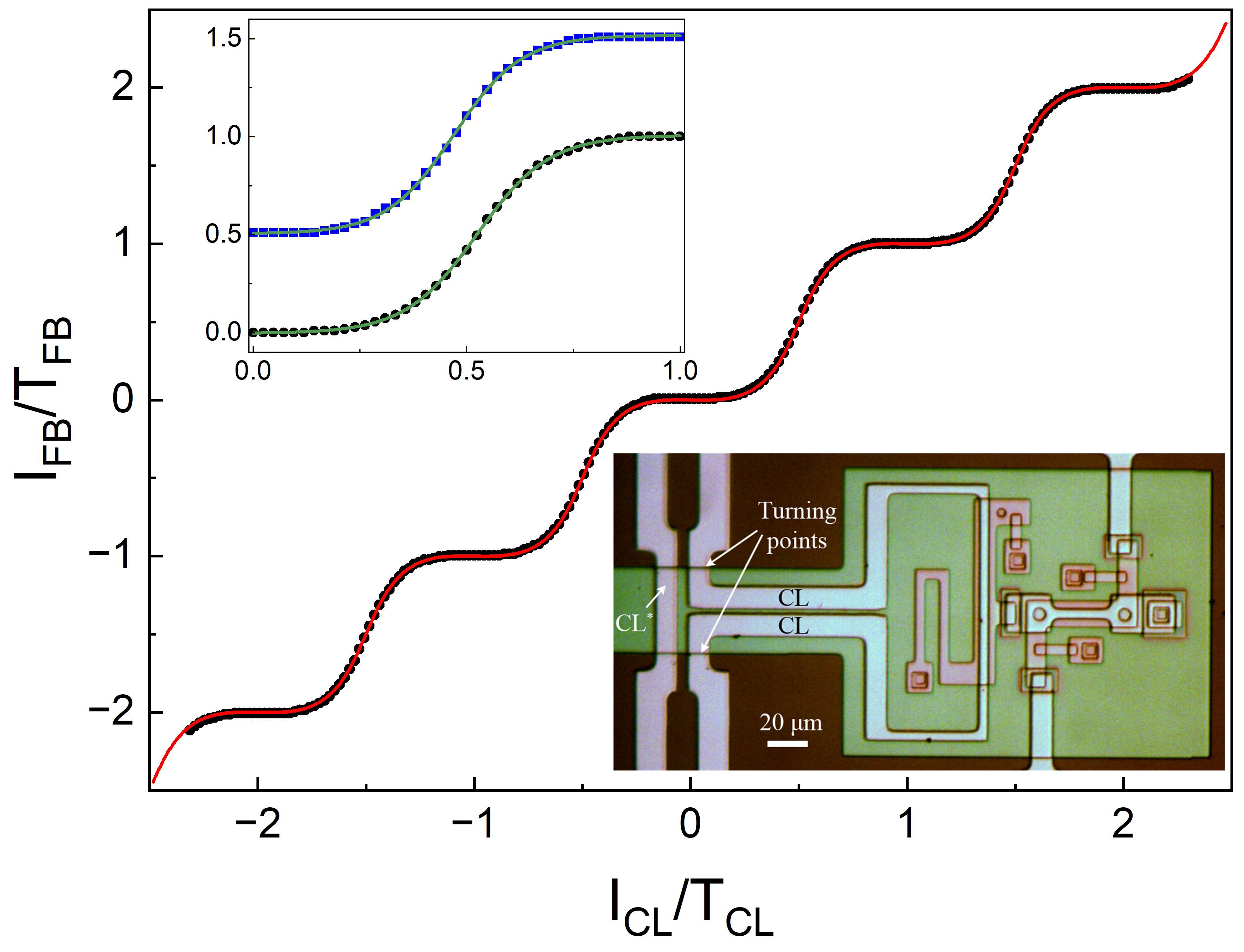}
\caption{
Transfer functions of the experimental samples.
Black dots correspond to the sample~1 (see photo in Fig.~\ref{fig:1_photo}); the red curve is a fit to Eq.~\eqref{eq:transfers}.
The upper inset shows a single period of the transfer function for the same neuron (black dots) and for a sample~2 (blue squares, shifted upward by 0.5 for clarity).
Green curves are fits to Eq.~\eqref{eq:logistic}.
The lower inset shows a photograph of the sample~2.
}
\label{fig:2_exp-TF}
\end{figure}

The main experimental result is shown in Fig.~\ref{fig:2_exp-TF}.
The measurements were performed in a $^4$He cryostat at 4.2~K using a feedback algorithm that stabilizes the magnetic flux in the readout element (see Refs.~\onlinecite{Sigma2023, tarasova2026capabilities}).
Compared with the previous setup, a specially designed system of cascaded RC filters was added to suppress noise, substantially improving measurement quality and enabling the magnetic flux stabilization accuracy to be enhanced to about \(3\cdot10^{-4}\,\Phi_0\).
The experimental TF of the fabricated sample (see black dots in Fig.~\ref{fig:2_exp-TF}) is well described by the quasiperiodic dependence~\eqref{eq:transfers} (red curve), with coefficients $\sigma_{fit}=-1.04$ and $\alpha_{fit}=0.36$, close to the target values.
The derivative at the period boundary is as small as ${f'(0)=-0.03}$.
The observed deviations from the target values do not exceed 5\%, which is even better than the expected design and fabrication accuracy.
The upper inset of Fig.~\ref{fig:2_exp-TF} shows a single period of the TF of the same sample (black dots), together with a fit to the logistic function~\eqref{eq:logistic}.
The root-mean-square deviation is ${3.4\cdot10^{-3}}$, very close to the theoretical minimum of ${3.1 \cdot 10^{-3}}$ reported in Ref.~\onlinecite{JETPL2024}. 
So, it is demonstrated that the sigma neuron design shown in present work experimentally demonstrates a sigmoidal transformation of an input signal represented by magnetic flux.

Achieving the target shape of the TF is the main result of this work, in contrast to the initial unsuccessful implementation attempts. In Refs.~\onlinecite{Sigma2023, tarasova2026capabilities}, the target conditions~\eqref{eq:alpha=0.377} and \eqref{eq:sigma=-1} were violated and the transfer function can be regarded as the sum of the target logistic component~\eqref{eq:logistic} and an unwanted linear one.
It is convenient to compare different neuron designs in terms of derivative at the period boundary. It was ${f'(0)=0.47}$ for the first design \cite{Sigma2023} and $f'(0)=0.29$ for the second one\cite{tarasova2026capabilities}. Similar curves were also obtained in a recent study \cite{schegolev2026digital}.
In addition to achieving the target shape of the TF, some improvements can be noted related to increased in the amplitude of the useful (sigmoidal) component of the TF and the sensitivity to the input signal.
Numerically, in the present work we have obtained $T_{fb}=54.1~\mu\text{A}$, which is 4.2 times larger than the amplitude of the logistic component of the first prototype \cite{Sigma2023} and 10 times larger than that for the second one \cite{tarasova2026capabilities}.
This was achieved mainly by shortening the sections of inductors $L$, $L_{out}$, and $L_{sq}$ located outside the overlap regions, which do not contribute to flux transfer.
As for the input sensitivity, in the present work we have $T_{cl}=0.87~\text{mA}$, which is 2.5 and 4 times smaller than that for the first~\cite{Sigma2023} and second\cite{tarasova2026capabilities} prototypes, respectively.
This was achieved mainly by fabricating the control line as a narrow strip in layer M3 above the wider input arms of the neuron in layer M2.
This increased the mutual inductances $M_{J}$ and $M_{a}$ to the control line while ensured the low enough self-inductances of the receiving neuron elements ``a'' and ``J''.

The main advance lies in the elimination of an unwanted linear component~\cite{Sigma2023, tarasova2026capabilities}.
We have shown in earlier works\cite{Sigma2023, FTT2024, JETPL2024, Gauss2023, razorenov2025transfer} that significant influence on ${f'(0)}$ may arise due to direct interaction of the input and readout elements which bypasses the neuron as the non-linear flux transformer.
Oddly enough, this interaction is mediated by the currents in the superconducting screen which is aimed to localize magnetic field within neuron elements (arms) and make them independent from each other. The localization occurs due to oppositely directed currents (``countercurrents'') induced in the screen beneath the strip by the Meissner effect. However, this localization is not a perfect one.
The main reason is that ``countercurrents'' have no sources within the screen, so they have to be closed through the rest area of the screen.
Therefore, the ``turning points'' arise at the intersection of CL and the screen boundary -- where  ``countercurrents'' become the ``return currents'' \textit{(see Fig.~6 in Ref.~\onlinecite{Sigma2023}).} 
When current $I_{cl}$ flows through the control line, ``return currents'' flow from the ``turning points'', spread across the entire area of the screen and induce an additional component to the output flux~\cite{Sigma2023,FTT2024}.

This ``return currents'' mediated interaction (hereafter RCM-interaction) is much weaker (ranges from a few to hundreds of fH)~\cite{Sigma2023,FTT2024,tarasova2026capabilities} than coupling of the neuron with the input and readout elements (a few pH).
In principle, interactions between all parts of a flux-based neuron can be taken into account within a generalized matrix model\cite{JETPL2024}.
However, Ref.~\cite{ionin2026matrix} noted that the coupling constant $M_{sq}$ between the input and readout elements has the greatest effect on the TF shape, at least, for the first prototype \cite{Sigma2023}.
Moreover, implementation of the sigma-neuron may be impossible in the case of a large  value of $M_{sq}$ (tens of fH) since it would require a negative target self-inductance $L_a$ \cite{JETPL2024}.
For this reason, suppression of the RCM-interaction represent a crucial issue when designing flux based superconducting neurons.

\begin{figure}
    \centering
        \includegraphics[width=0.96\linewidth]{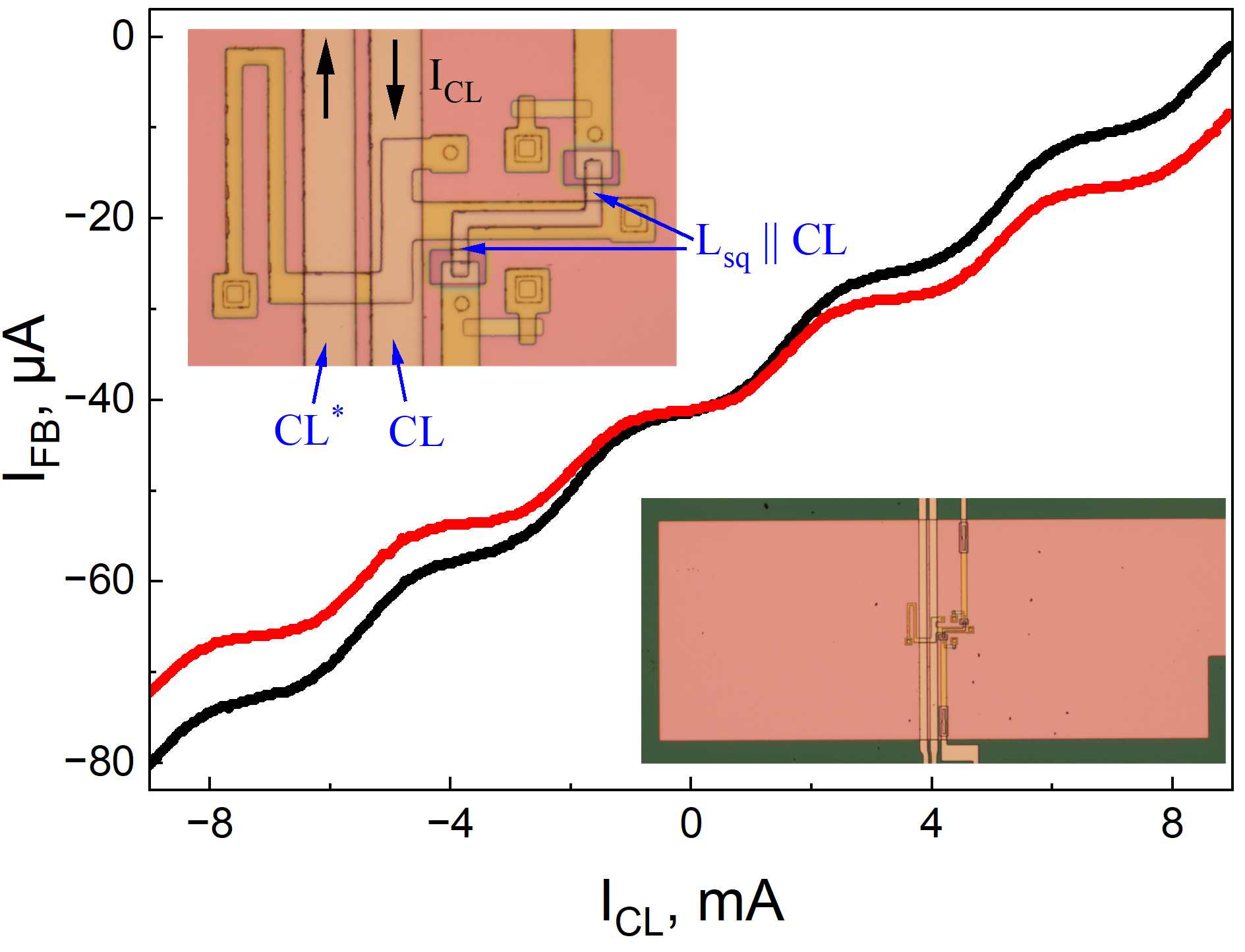}
        \caption{
        TF of a sigma neuron of the previous design (see Ref.~\onlinecite{tarasova2026capabilities}) with the current $I_{cl}$ flowing only through the main CL branch (black dots) and through both CL and CL$^*$ in opposite directions (red dots).
        The insets show photographs of this neuron on the screen (lower) and at higher magnification (upper).}
    \label{fig:3_rev-CL}
\end{figure}

In previous works we proposed several design solutions of this problem. Below, we will discuss their implementation details and effectiveness.
The simplest approach is to increase the screen dimensions \cite{Sigma2023}.
This reduces $M_{sq}$ by decreasing the density of the ``return currents''.
In Ref.~\onlinecite{tarasova2026capabilities}, increasing the screen dimensions from $0.1 \times 0.25$~mm to $0.4 \times 1$~mm (see also the lower inset of Fig.~\ref{fig:3_rev-CL}) reduced $M_{sq}$ by approximately an order of magnitude, but this was still insufficient to achieve the target TF shape.
The second method uses an additional (``reverse'') control line CL$^*$ (see Fig.~\ref{fig:1_photo}) carrying the current $I_{CL}$ in the opposite direction.
In this case, the ``turning points'' occur in pairs at the screen boundaries confining the return currents in between themselves and decreasing density of ``return currents'' elsewhere\cite{FTT2024}.
The third method involves complete orthogonalization of the elements CL and $L_{sq}$, with the latter positioned on the symmetry axis of the superconducting screen. This approach is based on expectation that the ``return currents'' have no component across CL at the symmetry axis of the screen\cite{JETPL2024}. The ``return currents'' density under the SQUID can be large, but not induce a magnetic flux due to the orientation perpendicular to $L_{sq}$. For this reason, the method does not require precise modeling. An additional advantage is the absence of extra elements that increase the size of the sample.

In this work, the target (logistical) shape of the TF was achieved due to implementation of the orthogonalization method combined with large screen size $0.4 \times 1$~mm and
the optimization of other sample elements. 
Indeed, the main difference between the neuron in Fig.~\ref{fig:1_photo} and the earlier designs\cite{ Sigma2023,tarasova2026capabilities} is the absence of SQUID loop sections parallel to the control line, where flux transfer by ``return currents'' is most efficient\cite{FTT2024, Sigma2023}.
Fabrication of $L_{sq}$ as shown in Fig.~\ref{fig:1_photo} is nontrivial solution since it requires the $L_{out}$ to pass over JJ-s of read-out element. For example, it is incompatible with the fabrication technologies used in previous experimental attempts\cite{Sigma2023,schegolev2026digital}, where top Nb layer was used as the counter electrodes of the JJ-s.

The ``reverse'' CL approach does not have such technological limitations.
Therefore, it can be used as a complement to the orthogonalization method, as well as in the case of a more complex shape of SQUID\cite{FTT2024}.
To illustrate this, we consider the operation of the ``reverse'' CL approach on a sample similar to the one described in Ref.~\onlinecite{tarasova2026capabilities} (see also the lower inset of Fig.~\ref{fig:3_rev-CL}) with Z-shaped ``sq'' element. 
Fig.~\ref{fig:3_rev-CL} shows that using CL and CL$^*$ simultaneously (red curve) reduces the slope of the TF.
The derivative at the period boundary decreases by nearly a factor of two, from ${f'(0)=0.33}$ for the black curve to ${f'(0)=0.19}$ for the red curve. For the sample on Fig.~\ref{fig:1_photo} target shape of TF was achieved without using CL$^*$ due to the already sufficiently small RCM-interaction. Therefore, the experimental curves in this case differ only slightly. 

Despite its technological simplicity, the ``reverse'' CL method complicates the sample layout: $I_{cl}$ must first flow along the CL in one direction, and then return via CL*.
An alternative way to bring the opposite ``turning points'' closer together relates to the change of the shape of CL. This method was implemented in sample~2 presented in lower inset in Fig.~\ref{fig:2_exp-TF}.
To significantly reduce the distance between the ``turning points'' without altering the neuron itself, the CL was fabricated $\Omega$-shaped.
The distance between ``turning points'' was reduced tenfold and became smaller than the neuron dimensions.
Furthermore, the ``turning points'' were located far from the SQUID. In this case there is no need for a large screen size, so it has been reduced 15-fold to dimensions of $140 \times 180$~$\mu$m.
Fitting the experimental TF of sample~2 to Eq.~\eqref{eq:transfers} gives $\sigma=-1.06\pm0.01$ and $\alpha=0.375\pm0.007$, again very close to the target values~\eqref{eq:sigma=-1} and \eqref{eq:alpha=0.377}.
The derivative at the period boundary is ${f'(0)=-0.04}$.
The input and output current periods, $T_{cl}=0.86~\text{mA}$ and $T_{fb}=53.9~\mu\text{A}$, are nearly identical to those of the sample~1.
Over its domain, the TF of the sample~2 is approximated by the logistic function~\eqref{eq:logistic} with a root-mean-square deviation of ${5.3 \cdot 10^{-3}}$.
Thus, the proposed $\Omega$-CL method allows for the miniaturization of a sample without the need to alter the neuron itself to preserve the target shape of TF.

\begin{figure}
    \centering
        \includegraphics[width=1\linewidth]{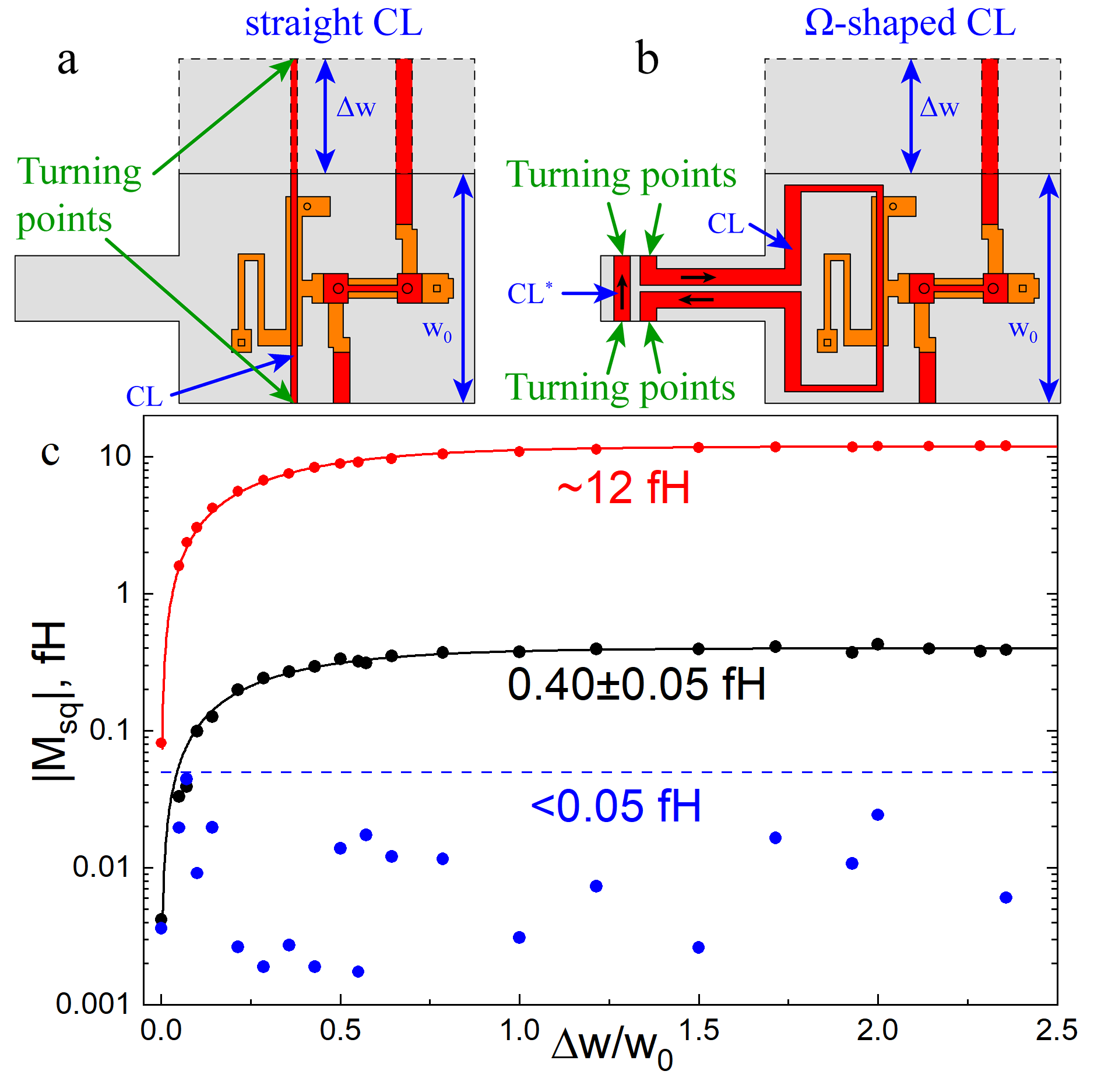}
        \caption{(a--b) Simulated geometries.
Black arrows indicate the direction of $I_{cl}$ in the main (CL) and reverse (CL$^*$) branches of the control line.
(c) Calculated $|M_{sq}|$ as the symmetry of the readout-element placement is broken.
}
    \label{fig:4_3D-MLSI}
\end{figure}

Reducing the screen dimensions is not the only way to miniaturizing flux-based neurons.
As mentioned in Ref.~\cite{tarasova2026capabilities}, another way relates to fabrication of all the required neurons on a single large superconducting screen. In this case, the density of the neurons will be determined by the size of the neurons themselves, rather than by the screen.
Such a geometry can arise when designing a layer of neurons in a multilayer ANN.
When neurons are arranged in an ANN layer, they may be shifted from the common screen axis of symmetry, which violates the main idea of the orthogonalization method.
To assess the prospects of achieving the target shape of TF for all neurons in a layer, we performed 3D-MLSI simulations for an orthogonally oriented SQUID and several control-line shapes.
We used the actual sample~2 design (see the lower inset of Fig.~\ref{fig:2_exp-TF}) and displaced one of the screen boundaries by $\Delta w$, thereby breaking the symmetry of the structure (see Fig.~\ref{fig:4_3D-MLSI}(a,b)).
The simulation results are shown by dots of different colors in Fig.~\ref{fig:4_3D-MLSI}(c).
First, consider a single straight CL (see Fig.~\ref{fig:4_3D-MLSI}(a) and red dots in Fig.~\ref{fig:4_3D-MLSI}(c)).
Increasing $\Delta w$ indeed increases $|M_{sq}|$ by two orders of magnitude, confirming the importance of the sample symmetry.
On the other hand, the dependence $|M_{sq}(\Delta w)|$
rapidly reaches a plateau at $\sim 12$~fH once the displacement exceeds the vertical dimension $w_0$.
For the neuron considered here, this value of $|M_{sq}|$ would produce a noticeable linear TF component and ${|f'(0)|\sim0.15}$.
However, this can readily be compensated by adjusting $L_{a}$ by approximately ${20\%}$.
For an $\Omega$-shaped CL (Fig.~\ref{fig:4_3D-MLSI}(b)), $|M_{sq}|$ also increases sharply before reaching a plateau at $\Delta w > w_0$ (black dots in Fig.~\ref{fig:4_3D-MLSI}(c)), but its magnitude is much smaller: $0.40 \pm 0.05$~fH.
This value of $|M_{sq}|$ gives a derivative at the period boundary of only ${|f'(0)|=0.005}$, which is an order of magnitude smaller than possible deviations due to fabrication-induced variations in inductances.
In other words, simply changing the CL shape outside the region of inductive coupling to the neuron from a straight line to an $\Omega$-shape suppresses $|M_{sq}|$ by 1.5 orders of magnitude and eliminates the need to adjust the shapes of the neuron arms.
  An $\Omega$-shaped CL can be supplemented with a ``reverse'' CL$^*$ branch (see Fig.~\ref{fig:4_3D-MLSI}(b)).
In this case, $|M_{sq}|<0.05$~fH over the entire range (see the blue dots in Fig.~\ref{fig:4_3D-MLSI}(c)).
This is one more order of magnitude smaller than that for a single $\Omega$-shaped CL and appears to be comparable to the numerical accuracy.
Thus, neuron placement on the symmetry axis of the superconducting screen is not a limiting factor in the design of flux-based neuron arrays if the CL shape is optimized.

In conclusion, we have successfully implemented a superconducting sigma neuron that transforms the input magnetic flux according to a logistic-type transfer function.
Using wxLL and 3D-MLSI modeling, we selected the shapes and sizes of the neuron elements to increase the output flux as well as sensitivity to the input one, while satisfying the generalized theoretical constraints on the inductances of the neuron arms.
We demonstrate that crosstalk between the readout and control elements can be effectively suppressed by arranging them orthogonally, employing a reverse control line, and implementing a novel method using a bent control line geometry.
The presented assessments of the effectiveness of the approaches used offering prospects for dense, energy-efficient superconducting neuromorphic computing devices.

\begin{acknowledgments}
Experimental research and numerical simulations were performed at ISSP RAS within Russian Science Foundation grant \#23-72-00053.

The samples were fabricated using the ``Cryointegral'' unique scientific
facility (No.~352529) at the Kotelnikov Institute of Radioengineering and
Electronics of the Russian Academy of Sciences.

We are grateful to A.~S.~Ionin, I.~E.~Tarasova and M.~S.~Sidel’nikov for
their help in performing the experiments.
We are also grateful to  M.~M.~Khapaev for providing wxLL and 3D-MLSI programs.

\end{acknowledgments}

\bibliography{bibtex}

\end{document}